\documentclass[sigconf,natbib=true,anonymous=false,balance=false]{acmart}

\usepackage{amsmath,booktabs}
\usepackage{algorithm,tabularx,colortbl,placeins,stfloats}
\usepackage[nospread,noshrink]{flushend}
\definecolor{FacetAlgorithmStage}{gray}{0.94}
\newcommand{\facettick}{\raisebox{-0.1ex}{\includegraphics[height=1.35ex]{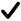}}}
\setcopyright{none}
\renewcommand\footnotetextcopyrightpermission[1]{}
\acmConference[SIGIR '27]{The 50th International ACM SIGIR Conference on Research and Development in Information Retrieval}{July 19--24, 2027}{San Jose, CA, USA}
\acmYear{2027}
\acmDOI{}
\acmISBN{}

\title[FacetRec: Composing Preference Facets]{FacetRec: Composing Preference Facets for Sequential Recommendation}
\author{Zesheng Li}
\affiliation{
  \department{School of Computer Science and Technology}
  \institution{University of Chinese Academy of Sciences}
  \country{China}
}
\email{lizesheng26@mails.ucas.ac.cn}

\author{Chengchang Pan}
\authornote{Corresponding authors: Chengchang Pan and Honggang Qi.}
\affiliation{
  \department{School of Computer Science and Technology}
  \institution{University of Chinese Academy of Sciences}
  \country{China}
}
\email{166353314@qq.com}

\author{Zhixuan Qi}
\affiliation{
  \institution{Xi'an Jiaotong-Liverpool University}
  \country{China}
}
\email{Zhixuan.Qi24@student.xjtlu.edu.cn}

\author{Honggang Qi}
\authornotemark[1]
\affiliation{
  \department{School of Computer Science and Technology}
  \institution{University of Chinese Academy of Sciences}
  \country{China}
}
\email{hgqi@ucas.ac.cn}
\renewcommand{\shortauthors}{Li et al.}

\newcommand{\std}[1]{\,{\scriptstyle\pm #1}}
\newcommand{\method}{\textsc{FacetRec}}
\newcommand{\LN}{\operatorname{LN}}
\newcommand{\Drop}{\operatorname{Drop}}
\newcommand{\softmax}{\operatorname{softmax}}

\newcommand{\CodeLink}{\href{https://github.com/LIZESHENG13/FacetRec}{GitHub}}

\begin{document}
\raggedbottom

\begin{abstract}
A user's history supports different next items through different
combinations of observations. A single scoring vector ties every
candidate to the same preference summary. We introduce \method,
which carries complementary preference facets from historical evidence
to candidate ranking. Queries anchored in the latest contextual state
and history mean allocate evidence competitively within the final
encoder layer. Log-sum-exp composition lets each candidate draw
support from the facets that match it. Next-item cross-entropy trains
the entire model jointly. We characterize evidence allocation and show
that composition induces a catalog mixture whose gradients distribute
target support across facets. Experiments on Amazon Beauty, Toys,
Sports, and Yelp achieve state-of-the-art performance, improving
Hit@20 by up to 17.93\% and NDCG@20 by up to 18.47\% over the
strongest baselines. The facet readout adds 132 stored parameters
and reduces measured matrix and attention FLOPs by 15.18\% on
Beauty. These results establish complementary preference composition
as a compact architecture for accurate sequential recommendation.

\end{abstract}

\ccsdesc[500]{Information systems~Recommender systems}
\keywords{Sequential recommendation, preference modeling, multiple interests, attention readout}

\maketitle

\begin{figure}[t]
  \centering
  \includegraphics[width=\columnwidth]{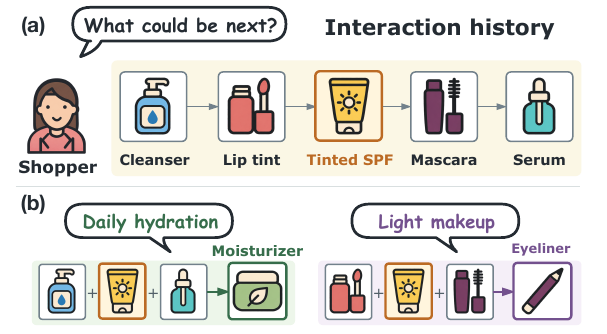}
  \caption{Different facets of one history support different candidate items.}
  \Description{A shopper's history contains cleanser, lip tint, tinted SPF, and mascara. Daily hydration and light makeup provide two views of the history that support candidates including moisturizer, eyeliner, and serum.}
  \label{fig:motivation}
\end{figure}

\section{Introduction}
\label{sec:introduction}

Sequential recommendation connects a user's past interactions to the
items they are likely to choose next. The sequence provides more than
an inventory of preferences: order, context, and relationships among
interactions determine which observations matter for a particular
choice. A recent purchase can signal an immediate need, while several
earlier interactions can jointly reveal a preference that becomes
relevant again. Learning these dependencies has driven the development
of recurrent, convolutional, and attention-based recommenders
\citep{hidasi2016gru4rec,tang2018caser,kang2018sasrec,sun2019bert4rec}.
The prediction challenge is to preserve the different reasons a user
might select the next item while ranking the alternatives together.

One history often contains evidence for several plausible choices.
As illustrated in Figure~\ref{fig:motivation}, a cleanser and sunscreen
can support a moisturizer, while mascara can support an eyeliner.
These candidates depend on different combinations of observations,
even though they are evaluated against the same sequence. Historical
proximity does not fully determine this relationship: distant events
can support the same preference, and adjacent events can serve
different needs. A recommender therefore needs to decide both which
historical evidence forms a preference and how that preference
contributes to each candidate's score.

Contextual encoders model these observations through causal and
bidirectional attention, spectral structure, and representation learning
\citep{kang2018sasrec,sun2019bert4rec,zhou2022fmlprec,du2023fearec,zhou2020s3rec,qiu2022duorec}.
A common ranking interface then matches one history vector against
all item embeddings, placing the burden of supporting different
candidates on the same summary. Multi-interest recommendation
establishes the value of preserving several user representations
\citep{li2019mind,cen2020comirec,tan2021sine}. The opportunity is to
connect differentiated views of contextual evidence directly to
candidate scores throughout the ranking process.

We introduce \method\ to make that connection. A contextual block
encodes the observed history, and the final encoder layer reads it
through two history-dependent queries: one anchored in the latest
state and one in the mean historical state. These queries form
\emph{preference facets}, each with its own historical attention and
item-scoring function. Competition across facets relates their
assignments of an event before attention is normalized across history.
Log-sum-exp composition then combines the facet scores separately
for each candidate. Thus, historical evidence remains differentiated
through the ranking stage, and ordinary next-item supervision trains
the complete architecture jointly. Our analysis links the competitive
allocation of historical evidence to the ranking gradients induced
by candidate-specific score composition.

We summarize our contributions in three points.
\begin{list}{\small\textbullet}{%
  \setlength{\leftmargin}{2em}%
  \setlength{\labelwidth}{0.4em}%
  \setlength{\labelsep}{0.45em}%
  \setlength{\itemindent}{0pt}%
  \setlength{\listparindent}{0pt}%
  \setlength{\topsep}{3pt}%
  \setlength{\partopsep}{0pt}%
  \setlength{\itemsep}{3pt}%
  \setlength{\parsep}{0pt}}
  \item We identify complementary history readout and candidate-level
  score composition as a design principle for preserving multiple
  preferences throughout sequential recommendation.
  \item We propose \method, which integrates history-derived queries,
  competitive evidence allocation, and facet-score composition within
  one encoder, with a theoretical account of evidence assignment
  and next-item ranking gradients.
  \item We validate \method\ across four datasets with controlled
  component studies and user-level analyses, demonstrating
  state-of-the-art accuracy with compact inference.
\end{list}

\section{Related Work}
\label{sec:related-work}

\paragraph{Sequential representation learning.}
Sequential recommenders encode dependencies among observed interactions
using recurrent states, local filters, and attention. GRU4Rec models
session transitions with recurrent networks, Caser extracts sequential
patterns through convolution, and SASRec and BERT4Rec develop causal
and bidirectional attention representations, respectively
\citep{hidasi2016gru4rec,tang2018caser,kang2018sasrec,sun2019bert4rec}.
FMLP-Rec and FEARec introduce spectral structure, while LRURec uses
linear recurrence to model long-range dependencies
\citep{zhou2022fmlprec,du2023fearec,yue2024lrurec}. A complementary line
strengthens learning through self-supervision, contrastive objectives,
and augmentation: S3-Rec models relationships among sequence attributes,
CL4SRec contrasts augmented histories, DuoRec addresses representation
degeneration, and BASRec balances relevance and diversity in training
augmentations
\citep{zhou2020s3rec,xie2022cl4srec,qiu2022duorec,dang2025basrec}.
TTA4SR augments prediction at inference, ReaRec performs latent
preference refinement, and eSASRec combines Transformer and training
improvements
\citep{dang2025tta4sr,tang2026rearec,tikhonovich2025esasrec}.
\method\ addresses the interface between contextual representations
and candidate ranking, learning differentiated readouts directly
through the next-item objective.

\paragraph{Preference dynamics and disentanglement.}
User preferences reflect both persistent tastes and immediate intent.
NARM combines recurrent session context with attentive intent modeling,
while STAMP uses the last interaction and session memory to represent
current and general interests
\citep{li2017narm,liu2018stamp}. SDM couples current-session encoding
and long-term behavior through gated fusion, and SLi-Rec adaptively
integrates long- and short-term preferences using contextual information
\citep{lv2019sdm,yu2019slirec}. CLSR introduces separate encoders and
proxy-based contrastive supervision to disentangle interests at
different time scales \citep{zheng2022clsr}. These approaches establish
the importance of representing complementary aspects of behavior.
In \method, the latest-state and mean-state summaries initialize
two queries over a shared contextual memory. Both select evidence
across the observed prefix, retaining distinct contributions to the
next-item ranking objective and each unseen candidate item through
a shared end-to-end scoring function.

\paragraph{Multiple-interest recommendation.}
Multiple user representations allow a history to support different
candidate items. MIND extracts interests through dynamic routing and
uses label-aware attention for training; ComiRec develops routing- and
self-attention-based extraction together with interest aggregation;
and SINE activates sparse interests from a concept pool
\citep{li2019mind,cen2020comirec,tan2021sine}. These works establish
interest extraction and aggregation as central components of preference
modeling. \method\ forms its facets from contextual history states:
the latest-state and mean-state anchors supply distinct observed views,
competition relates their historical assignments, and log-sum-exp
preserves their separate item scores. This coupling unifies facet
formation and candidate-dependent composition in an end-to-end model
of historical evidence and candidate ranking.

MGNM couples graph aggregation to capsule interest extraction, BIPCL
uses shared intent prototypes and contrastive alignment, and FAME
predicts through head-specific experts and learned head gates
\citep{tian2022mgnm,zhang2026bipcl,liu2025fame}. \method\
keeps the encoder and catalog table shared, derives its queries from the
current history, and exposes each facet's candidate score before
composition. This gives a direct comparison between evidence assignment
and item-level support; the facets learn jointly from the same
next-item ranking objective and shared item embeddings.

\paragraph{Attention readout and evidence allocation.}
Attention aggregates input evidence into prediction states
\citep{vaswani2017attention}. Set Transformer pools sets through learned
seed queries, and Slot Attention introduces competition among latent
slots when assigning input features
\citep{lee2019settransformer,locatello2020slotattention}.
\method\ uses history-derived anchors within the final sequence encoder
layer and combines two normalization axes: responsibilities compare
facets for an event, and historical attention compares events for a
facet. Our allocation identity gives an explicit characterization of
this interaction. The catalog-mixture interpretation further connects
the resulting readouts to the gradients of the next-item ranking loss,
providing a common account of evidence assignment and item scoring.

Temporal attention and scalable catalog objectives address complementary
systems concerns. Contextualized temporal attention uses a mixture of
time kernels selected from the current context
\citep{wu2020dejavu}; our item-ID setting therefore tests an
age-conditioned kernel control rather than assuming event timestamps.
For large catalogs, Scalable Cross-Entropy (SCE) selects informative
items with bucketed maximum-inner-product search to approximate the
softmax denominator \citep{mezentsev2024sce}. The shared dot-product
catalog in \method\ supports exact chunked evaluation of the training
denominator while preserving every candidate's facet-specific support.

\section{Method}
\label{sec:method}

\begin{figure*}[t]
  \centering
  \includegraphics[width=\textwidth]{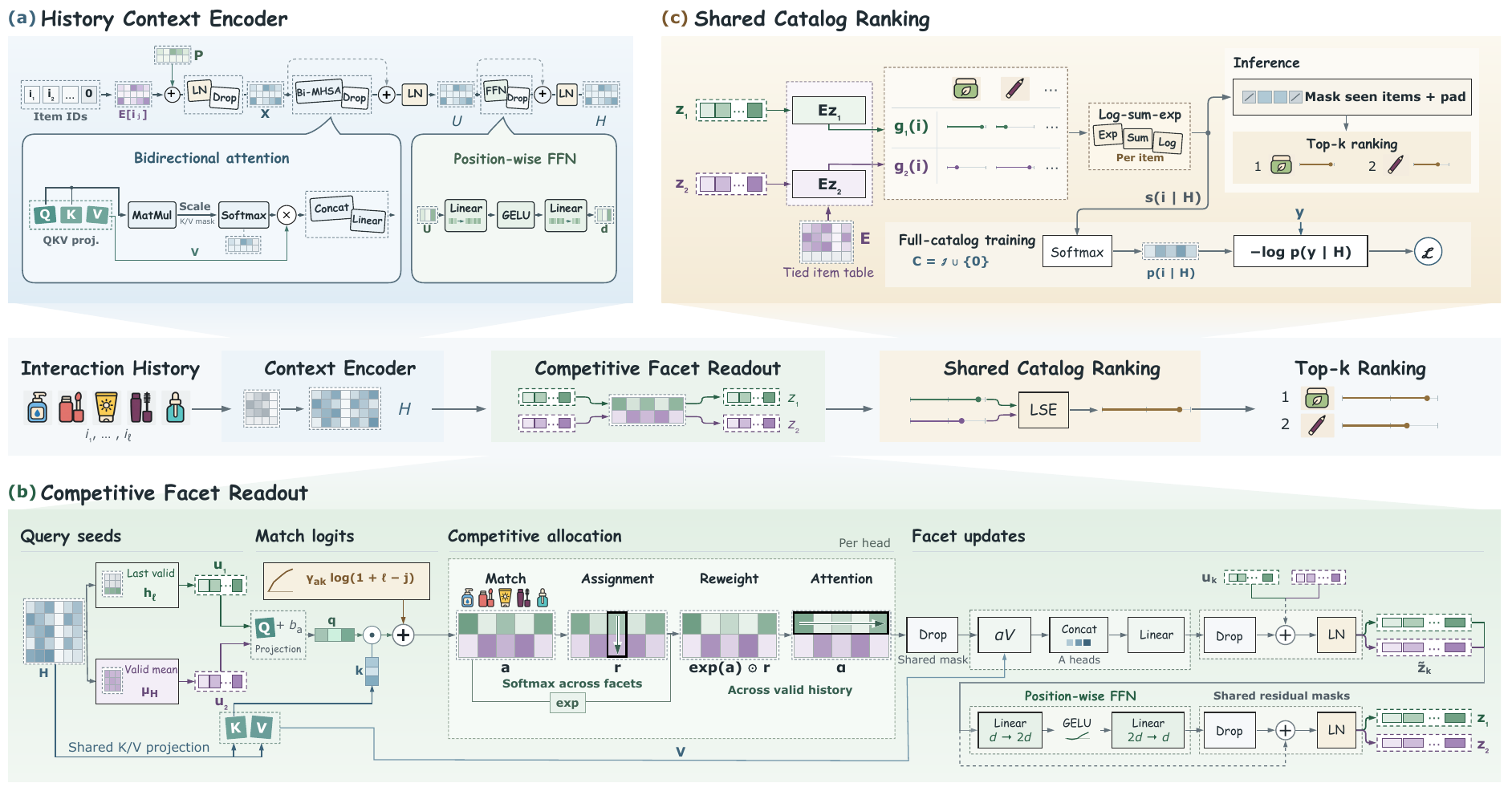}
  \caption{Overview of \method: history encoding, competitive facet readout, and candidate scoring.}
  \Description{Architecture with a contextual history block, history-derived facet queries, competitive evidence allocation, and shared catalog scoring.}
  \label{fig:framework}
\end{figure*}

Figure~\ref{fig:framework} shows \method's contextual history block,
competitive final-layer readout, and shared-embedding ranking head.
The readout reuses the final layer's projections and feed-forward
network to carry two preference facets into candidate scoring.

\subsection{Problem Setting}

Let $\mathcal I=\{1,\ldots,N\}$ denote the item catalog and
$H_t=(i_1,\ldots,i_t)$ a user's observed history. The task is to rank
candidates for the next interaction $y=i_{t+1}$. The input consists
of the most recent $\ell=\min(t,L)$ interactions in chronological
order, right-padded to length $L$, with valid positions
$\mathcal V_H=\{1,\ldots,\ell\}$. A shared table
$E\in\mathbb R^{(N+1)\times d}$ supplies item embeddings $e_i$ for both
history encoding and scoring; class $0$ is reserved for padding.
\method\ maps the history to two complementary preference facets,
$z_1,z_2\in\mathbb R^d$, each with a historical attention distribution
and a catalog-scoring function. Next-item supervision trains the
facets and encoder jointly.

\subsection{Contextual History States}
\label{sec:context}

Item and position embeddings first form the input states,
\begin{equation}
 x_j=\Drop\!\left(\LN(e_{i_j}+p_j)\right).
 \label{eq:input}
\end{equation}
One bidirectional Transformer block contextualizes the observed
interactions using multi-head self-attention and a pointwise
feed-forward network
\citep{vaswani2017attention,ba2016layernorm}:
\begin{equation}
 \begin{aligned}
 U&=\LN\!\left(X+\Drop(\operatorname{MHSA}(X))\right),\\
 H&=\LN\!\left(U+\Drop(\operatorname{FFN}(U))\right).
 \end{aligned}
 \label{eq:context}
\end{equation}
Padding positions are excluded as attention keys and values. Every
valid state $h_j$ can therefore combine evidence from the observed
prefix; training prefixes end before their targets. These contextual states
supply both the memory and the initial views for the facet readout:
\begin{equation}
 u_1=h_\ell,\qquad
 u_2=\frac{1}{\ell}\sum_{j\in\mathcal V_H}h_j.
 \label{eq:anchors}
\end{equation}
The latest-state anchor retains the history endpoint, while the mean
anchor aggregates the prefix. Both depend on the current history and
receive ranking gradients. These constructions yield distinct readout
views without learned query embeddings.

\subsection{Competitive Facet Readout}
\label{sec:readout}

The final layer turns the two anchors into preference facets through
shared historical keys and values. For facet $k\in\{1,2\}$ and
attention head $a$ of dimension $d_h=d/A$, its projections are
\begin{equation}
 \begin{aligned}
 q_k^a&=W_Q^a u_k+b_Q^a+b^a,\\
 k_j^a&=W_K^a h_j+b_K^a,\qquad
 v_j^a=W_V^a h_j+b_V^a,
 \end{aligned}
 \label{eq:qkv}
\end{equation}
where $b^a$ is a learned shared query offset. Content matching and
relative age jointly determine the relevance of event $j$ to facet $k$:
\begin{equation}
 a_{kj}^a=\frac{(q_k^a)^\top k_j^a}{\sqrt{d_h}}
             +\gamma_k^a\log(1+\ell-j).
 \label{eq:affinity}
\end{equation}
Each head learns a recency coefficient for each facet, allowing the two
views to adapt positional preferences alongside content affinities.
We compare facets at each event through
a responsibility, then use it to normalize evidence over valid events:
\begin{equation}
 r_{kj}^a=\frac{\exp(a_{kj}^a)}{\sum_{v=1}^{2}\exp(a_{vj}^a)},
 \label{eq:responsibility}
\end{equation}
\begin{equation}
 \alpha_{kj}^a=
 \frac{\exp(a_{kj}^a)r_{kj}^a}
 {\sum_{m\in\mathcal V_H}\exp(a_{km}^a)r_{km}^a}.
 \label{eq:allocation}
\end{equation}
The first normalization measures an event's relative association with
each facet; the second determines its weight within a facet's history
readout. This interaction preserves soft assignments while making the
two attention distributions depend on each other. The readout then
uses the final Transformer layer's output projection, residual
connections, and feed-forward network to obtain
\begin{equation}
 \begin{aligned}
 c_k&=W_O\operatorname{Concat}_{a=1}^{A}
          \left(\sum_{j\in\mathcal V_H}\alpha_{kj}^a v_j^a\right)+b_O,\\
 \widetilde z_k&=\LN\!\left(u_k+\Drop(c_k)\right),\\
 z_k&=\LN\!\left(\widetilde z_k+
                    \Drop(\operatorname{FFN}(\widetilde z_k))\right).
 \end{aligned}
 \label{eq:facet-update}
\end{equation}
At inference, one contextual block and this final-layer
readout produce both preference vectors in a single forward path.

The allocation remains soft: an event can support both queries,
while competition adjusts its relative contribution to each view.
The history-derived residuals preserve the queries' different
starting contexts as their attention reads the shared memory. Because
the same keys and values are available to both queries, differences
in their readouts reflect how the queries weight the same encoded
events. The resulting facet vectors enter the item scorer separately.

\subsection{Composing Facets for Item Ranking}
\label{sec:composition}

The ranking head retains a separate score for each facet and combines
them for each candidate:
\begin{equation}
 g_k(i)=e_i^\top z_k,\qquad
 s(i\mid H)=\log\sum_{k=1}^{2}\exp(g_k(i)).
 \label{eq:composition}
\end{equation}
A candidate that aligns with one facet can receive strong support
from that view, while another candidate can draw on a different
combination of facets. The resulting score carries differentiated
historical evidence into the item comparison. Full-catalog next-item
cross-entropy provides the joint learning objective:
\begin{equation}
 \begin{aligned}
 p(i\mid H)&=\frac{\exp(s(i\mid H))}
                 {\sum_{j\in\mathcal C}\exp(s(j\mid H))},\\
 \mathcal L(H,y)&=-\log p(y\mid H),\qquad
 \mathcal C=\mathcal I\cup\{0\}.
 \end{aligned}
 \label{eq:loss}
\end{equation}
The padding class has zero target mass. Gradients update the shared
embeddings, contextual states, facet readout, and recency coefficients
through the same next-item loss. At recommendation time, observed
items and padding are masked before selecting the top-ranked candidates.
Algorithm~\ref{alg:facetrec} summarizes the shared scoring procedure,
joint learning, and recommendation. Both facets use the same item
embeddings, keeping candidate comparison in a shared representation
space throughout catalog scoring.

\begin{algorithm}[t]
\caption{Training and Inference of \method}
\label{alg:facetrec}
\normalsize
\raggedright
\noindent\textbf{Input:} training pairs $\mathcal D_{\mathrm{tr}}$, validation
pairs $\mathcal D_{\mathrm{val}}$, query history $H_t$, cutoff $k$.\par
\noindent\textbf{Output:} learned parameters $\theta^*$ and recommendations
$\mathcal R_k$.\par\smallskip
\setlength{\tabcolsep}{2.4pt}
\renewcommand{\arraystretch}{1.05}
\begin{tabularx}{\linewidth}{@{}rX@{}}
\rowcolor{FacetAlgorithmStage}[0pt][0pt]
\multicolumn{2}{@{}l@{}}{\strut\textbf{Shared scoring: $\operatorname{Score}_{\theta}(H_t)$}}\\
1: & Encode $H_t$ into contextual states $H$ by Eqs.~\eqref{eq:input}--\eqref{eq:context}.\\
2: & Form latest-state and mean anchors $u_1,u_2$ by Eq.~\eqref{eq:anchors}.\\
3: & Compute projections and age-biased affinities by Eqs.~\eqref{eq:qkv}--\eqref{eq:affinity}.\\
4: & Normalize across facets to obtain $r$ by Eq.~\eqref{eq:responsibility}.\\
5: & Normalize over valid history to obtain $\alpha$ by Eq.~\eqref{eq:allocation}.\\
6: & Update $z_1,z_2$ with residual attention and FFN by Eq.~\eqref{eq:facet-update}.\\
7: & \textbf{return} composed catalog scores $s$ by Eq.~\eqref{eq:composition}.\\
\rowcolor{FacetAlgorithmStage}[0pt][0pt]
\multicolumn{2}{@{}l@{}}{\strut\textbf{Joint training}}\\
8: & Initialize all trainable parameters $\theta$.\\
9: & \textbf{while} the stopping rule is not met \textbf{do}\\
10: & \hspace*{1em}Draw $\mathcal B\subset\mathcal D_{\mathrm{tr}}$; score its histories with $\operatorname{Score}_{\theta}$ in training mode.\\
11: & \hspace*{1em}Update all $\theta$ using the batch-average loss in Eq.~\eqref{eq:loss}.\\
12: & \textbf{end while}\\
13: & Select $\theta^*$ by validation Hit@20 on $\mathcal D_{\mathrm{val}}$.\\
\rowcolor{FacetAlgorithmStage}[0pt][0pt]
\multicolumn{2}{@{}l@{}}{\strut\textbf{Inference}}\\
14: & Compute $s\gets\operatorname{Score}_{\theta^*}(H_t)$ in evaluation mode.\\
15: & Mask padding and all observed items; \textbf{return} $\mathcal R_k\gets\operatorname{TopK}(s,k)$.\\
\end{tabularx}
\end{algorithm}

\subsection{Properties of Facet Allocation and Composition}
\label{sec:analysis}

The architecture links evidence assignment to ranking in two ways:
competition changes the relative association of events with facets,
and composition assigns learning signals according to item-level
support. We characterize both mechanisms below; the attention identities
refer to weights before dropout.

\begin{proposition}[Relative evidence allocation]
\label{prop:allocation}
Fix one head and two valid history positions $j,m$. With two facets,
write $\delta_j=a_{1j}-a_{2j}$. The competitive weights in
Eq.~\eqref{eq:allocation} satisfy
\begin{equation}
 \frac{\alpha_{1j}\alpha_{2m}}{\alpha_{2j}\alpha_{1m}}
       =\exp\!\left(2(\delta_j-\delta_m)\right).
 \label{eq:allocation-odds}
\end{equation}
\end{proposition}
\begin{proof}
Let $D_j=\sum_v\exp(a_{vj})$. The unnormalized event weight
for facet $k$ is $w_{kj}=\exp(2a_{kj})/D_j$.
If $Z_k=\sum_m w_{km}$, then
$\alpha_{1j}/\alpha_{2j}=(Z_2/Z_1)\exp(2\delta_j)$.
Taking the ratio of this identity at $j$ and $m$ cancels the
normalizers and gives Eq.~\eqref{eq:allocation-odds}.
\end{proof}

Independent per-query softmax yields the exponent
$\delta_j-\delta_m$. Competition doubles this log-odds difference,
sharpening the relative association of historical events with the
facet that favors them more. This is an allocation property; its
ranking effect is evaluated through the component controls.

If both facets assign the same relative preference to all events,
$\delta_j$ is constant and competitive and independent attention coincide.
Competition consequently responds to relative evidence differences,
preserving shared evidence when the two queries agree. Differentiated
assignments can benefit distinct intents or overemphasize noisy evidence;
the paired user analysis measures both directions under a shared catalog.

\begin{proposition}[Catalog mixture and facet gradients]
\label{prop:mixture}
Define $Z_k=\sum_{i\in\mathcal C}\exp(g_k(i))$ and
$p_k(i)=\exp(g_k(i))/Z_k$. The probability in
Eq.~\eqref{eq:loss} is the mixture
\begin{equation}
 p(i\mid H)=\sum_{k=1}^{2}\lambda_k p_k(i),\qquad
 \lambda_k=\frac{Z_k}{\sum_v Z_v}.
 \label{eq:mixture}
\end{equation}
Let $\rho_k(i)=\softmax_k(g_k(i))$. Treating the facet states as
the inputs to the ranking head, their loss gradients are
\begin{equation}
 \frac{\partial\mathcal L}{\partial z_k}
 =\sum_{i\in\mathcal C}p(i\mid H)\rho_k(i)e_i
       -\rho_k(y)e_y.
 \label{eq:facet-gradient}
\end{equation}
\end{proposition}
\begin{proof}
Since $\exp(s(i))=\sum_k\exp(g_k(i))$, the catalog normalizer
is $\sum_k Z_k$, giving Eq.~\eqref{eq:mixture}. By the chain rule,
the derivatives
$\partial s(i)/\partial z_k=\rho_k(i)e_i$ and
$\partial\mathcal L/\partial s(i)=p(i\mid H)-\mathbf 1\{i=y\}$
give Eq.~\eqref{eq:facet-gradient} after summing over the item catalog.
\end{proof}

The target term weights each facet by its support for the positive
item, while the catalog term combines predicted probability and
facet responsibility for competing items. Thus, the ranking objective
learns the facets through candidate-dependent contributions. The score
also satisfies
\begin{equation}
 \max_k g_k(i)\ \leq\ s(i\mid H)\ \leq\
       \max_k g_k(i)+\log 2.
 \label{eq:score-bound}
\end{equation}
The lower bound retains the strongest facet support. The upper
bound follows by replacing every term in the sum with the largest
exponential. Agreement between the facets can further increase a
candidate's composed score within this bound. The contribution above
the maximum depends on the gap between the two facet scores. It is
largest when the two scores coincide and decreases as the gap between the stronger and weaker scores grows.

\paragraph{Computational complexity.}
With a history-only gate, a weighted sum of dot-product head scores is
itself a single dot product: $\sum_k w_k(H)e_i^\top z_k
=e_i^\top\sum_k w_k(H)z_k$. Log-sum-exp instead gives each item
its own facet responsibility. Its score Hessian with respect to a
continuous candidate embedding is
$\rho_1\rho_2(z_1-z_2)(z_1-z_2)^\top$, distinguishing differentiated
candidate support from a history-level average of facet vectors
in one shared query.

For a history of length $\ell$, contextual encoding costs
$\mathcal O(\ell^2d+\ell d^2)$. Reusing the final layer's projections
and feed-forward network, the two-query readout costs
$\mathcal O(\ell d^2+\ell d)$ and uses a $2\times\ell$ attention
matrix per head. Full-catalog scoring costs $\mathcal O(Nd)$,
giving a total of $\mathcal O(\ell^2d+\ell d^2+Nd)$ for encoding
and scoring.

\section{Experiments}
\label{sec:experiments}

We evaluate ranking quality, isolate readout contributions under
matched training, measure prediction cost, and examine how facets
support candidate recommendations.

\subsection{Experimental Setup}
\label{sec:setup}

\begin{table*}[t]
  \centering\small
  \caption{Full-catalog recommendation performance (\%).}
  \label{tab:overall}
  \begin{tabular*}{\textwidth}{@{\extracolsep{\fill}}lc*{8}{c}@{}}
\toprule
 & & \multicolumn{2}{c}{Beauty} & \multicolumn{2}{c}{Toys} & \multicolumn{2}{c}{Sports} & \multicolumn{2}{c}{Yelp}\\
\cmidrule(lr){3-4}\cmidrule(lr){5-6}\cmidrule(lr){7-8}\cmidrule(lr){9-10}
Method & Venue & H@20 & N@20 & H@20 & N@20 & H@20 & N@20 & H@20 & N@20\\
\midrule
SASRec & ICDM '18 & $7.94\std{0.24}$ & $3.27\std{0.13}$ & $8.47\std{0.10}$ & $3.89\std{0.10}$ & $4.12\std{0.16}$ & $1.72\std{0.08}$ & $6.02\std{0.10}$ & $2.36\std{0.08}$\\
BERT4Rec & CIKM '19 & $6.16\std{0.13}$ & $2.70\std{0.03}$ & $4.32\std{0.19}$ & $1.96\std{0.07}$ & $3.36\std{0.10}$ & $1.43\std{0.06}$ & $4.91\std{0.07}$ & $1.95\std{0.03}$\\
MIND & CIKM '19 & $6.36\std{0.27}$ & $2.72\std{0.16}$ & $5.46\std{0.24}$ & $2.50\std{0.11}$ & $3.72\std{0.26}$ & $1.54\std{0.10}$ & $6.14\std{0.11}$ & $2.44\std{0.05}$\\
ComiRec-SA & KDD '20 & $8.13\std{0.14}$ & $3.63\std{0.07}$ & $7.64\std{0.11}$ & $3.55\std{0.01}$ & $5.02\std{0.03}$ & $2.19\std{0.03}$ & $5.11\std{0.09}$ & $2.02\std{0.03}$\\
SINE & WSDM '21 & $9.43\std{0.44}$ & $4.24\std{0.17}$ & $8.62\std{0.88}$ & $4.17\std{0.40}$ & $5.57\std{0.05}$ & $2.49\std{0.02}$ & $7.57\std{0.06}$ & $3.06\std{0.02}$\\
LRURec & WSDM '24 & $11.87\std{0.28}$ & $6.18\std{0.08}$ & $11.93\std{0.27}$ & $6.42\std{0.18}$ & $7.21\std{0.20}$ & $3.55\std{0.07}$ & $8.53\std{0.09}$ & $3.47\std{0.03}$\\
DiffuRec & TOIS '24 & $10.85\std{0.15}$ & $5.54\std{0.08}$ & $8.17\std{3.43}$ & $4.40\std{2.16}$ & $5.52\std{0.58}$ & $2.65\std{0.45}$ & $7.23\std{0.44}$ & $3.20\std{0.16}$\\
BASRec & AAAI '25 & $11.53\std{0.18}$ & $5.38\std{0.10}$ & $11.98\std{0.04}$ & $6.01\std{0.04}$ & $6.22\std{0.09}$ & $2.85\std{0.01}$ & $7.75\std{0.05}$ & $3.06\std{0.02}$\\
FAME & WSDM '25 & $11.72\std{0.05}$ & $5.90\std{0.12}$ & $12.00\std{0.24}$ & $6.37\std{0.05}$ & $6.98\std{0.10}$ & $3.32\std{0.04}$ & $8.91\std{0.04}$ & $3.64\std{0.01}$\\
TTA4SR & SIGIR '25 & $9.51\std{0.18}$ & $4.11\std{0.20}$ & $10.18\std{0.38}$ & $4.83\std{0.34}$ & $5.32\std{0.05}$ & $2.21\std{0.08}$ & $6.59\std{0.14}$ & $2.54\std{0.05}$\\
ADRec & KDD '25 & $11.34\std{0.13}$ & $5.61\std{0.08}$ & $11.42\std{0.31}$ & $5.99\std{0.16}$ & $6.54\std{0.16}$ & $3.09\std{0.06}$ & $9.05\std{0.25}$ & $3.73\std{0.09}$\\
FMRec & IJCAI '25 & $12.32\std{0.05}$ & $6.41\std{0.05}$ & $11.96\std{0.11}$ & $6.51\std{0.05}$ & $6.89\std{0.07}$ & $3.38\std{0.00}$ & $7.01\std{0.02}$ & $3.02\std{0.01}$\\
eSASRec & RecSys '25 & $11.53\std{0.26}$ & $5.42\std{0.15}$ & $11.40\std{0.10}$ & $5.86\std{0.09}$ & $7.21\std{0.11}$ & $3.27\std{0.01}$ & $\underline{9.38}\std{0.05}$ & $\underline{3.90}\std{0.03}$\\
FAVE & SIGIR '26 & $12.08\std{0.10}$ & $6.26\std{0.07}$ & $11.95\std{0.27}$ & $6.59\std{0.20}$ & $5.34\std{3.12}$ & $2.50\std{1.53}$ & $8.56\std{0.34}$ & $3.15\std{0.01}$\\
ConFM & IJCAI '26 & $9.26\std{0.52}$ & $4.75\std{0.31}$ & $8.55\std{0.21}$ & $4.67\std{0.10}$ & $4.47\std{0.04}$ & $2.10\std{0.03}$ & $5.05\std{0.02}$ & $2.01\std{0.04}$\\
PreDiff & NeurIPS '26 & $\underline{12.83}\std{0.10}$ & $\underline{6.52}\std{0.04}$ & $\underline{13.42}\std{0.13}$ & $\underline{7.15}\std{0.07}$ & $\underline{7.37}\std{0.19}$ & $\underline{3.55}\std{0.08}$ & $8.13\std{0.24}$ & $3.31\std{0.10}$\\
\midrule
\textbf{FacetRec} & -- & $\mathbf{14.13}\std{0.13}$ & $\mathbf{7.16}\std{0.16}$ & $\mathbf{14.48}\std{0.15}$ & $\mathbf{7.66}\std{0.09}$ & $\mathbf{8.70}\std{0.04}$ & $\mathbf{4.21}\std{0.04}$ & $\mathbf{9.64}\std{0.15}$ & $\mathbf{4.01}\std{0.08}$\\
\bottomrule
\end{tabular*}

\end{table*}

\begin{table}[t]
  \centering\small
  \caption{Statistics of the evaluated datasets.}
  \label{tab:datasets}
  \setlength{\tabcolsep}{4pt}
  \begin{tabular}{@{}lrrrr@{}}
\toprule
Dataset & Users & Items & Interactions & $L$\\
\midrule
Beauty & 22,363 & 12,101 & 198,502 & 50\\
Toys & 19,412 & 11,924 & 167,597 & 50\\
Sports & 35,598 & 18,357 & 296,337 & 50\\
Yelp & 41,801 & 26,512 & 1,022,604 & 200\\
\bottomrule
\end{tabular}

\end{table}

\begin{table*}[!b]
  \centering\small
  \setlength{\tabcolsep}{2pt}
  \caption{Component ablations, encoder direction, and recency controls (\%).}
  \label{tab:matched}
  \label{tab:ablations}
  \begin{tabular*}{\textwidth}{@{\extracolsep{\fill}}lccc*{8}{c}@{}}
\toprule
 & \multicolumn{3}{c}{Added modules} & \multicolumn{2}{c}{Beauty} & \multicolumn{2}{c}{Toys} & \multicolumn{2}{c}{Sports} & \multicolumn{2}{c}{Yelp}\\
\cmidrule(lr){2-4}\cmidrule(lr){5-6}\cmidrule(lr){7-8}\cmidrule(lr){9-10}\cmidrule(lr){11-12}
Configuration & Q & C & S & H@20 & N@20 & H@20 & N@20 & H@20 & N@20 & H@20 & N@20\\
\midrule
\multicolumn{12}{@{}l}{\textit{Progressive construction}}\\
Encoder only & -- & -- & -- & $12.34\std{0.11}$ & $6.41\std{0.08}$ & $12.64\std{0.04}$ & $6.83\std{0.04}$ & $7.10\std{0.07}$ & $3.49\std{0.01}$ & $9.01\std{0.18}$ & $3.68\std{0.09}$\\
+ Dual queries & \facettick & -- & -- & $13.41\std{0.12}$ & $6.78\std{0.07}$ & $13.96\std{0.01}$ & $7.33\std{0.03}$ & $8.09\std{0.13}$ & $3.89\std{0.09}$ & $9.26\std{0.11}$ & $3.79\std{0.09}$\\
+ Competition & \facettick & \facettick & -- & $13.49\std{0.11}$ & $6.85\std{0.10}$ & $13.94\std{0.11}$ & $7.38\std{0.04}$ & $8.12\std{0.08}$ & $3.92\std{0.05}$ & $9.34\std{0.11}$ & $3.81\std{0.05}$\\
+ Composition (\textbf{FacetRec}) & \facettick & \facettick & \facettick & $\mathbf{14.13}\std{0.13}$ & $\mathbf{7.16}\std{0.16}$ & $\mathbf{14.48}\std{0.15}$ & $\mathbf{7.66}\std{0.09}$ & $\mathbf{8.70}\std{0.04}$ & $\mathbf{4.21}\std{0.04}$ & $\mathbf{9.64}\std{0.15}$ & $\mathbf{4.01}\std{0.08}$\\
\midrule
\multicolumn{12}{@{}l}{\textit{Component replacements in the full model}}\\
Independent attention & \facettick & -- & \facettick & $14.05\std{0.09}$ & $7.10\std{0.05}$ & $14.28\std{0.15}$ & $7.44\std{0.03}$ & $8.60\std{0.06}$ & $4.11\std{0.05}$ & $9.43\std{0.06}$ & $3.90\std{0.03}$\\
Shared query anchor & \facettick & \facettick & \facettick & $12.31\std{0.12}$ & $6.39\std{0.03}$ & $12.62\std{0.11}$ & $6.87\std{0.06}$ & $7.12\std{0.04}$ & $3.53\std{0.07}$ & $8.97\std{0.07}$ & $3.66\std{0.02}$\\
Max-score fusion & \facettick & \facettick & -- & $13.66\std{0.06}$ & $6.83\std{0.02}$ & $14.16\std{0.26}$ & $7.45\std{0.18}$ & $8.45\std{0.07}$ & $4.10\std{0.07}$ & $9.60\std{0.02}$ & $3.94\std{0.03}$\\
No recency bias & \facettick & \facettick & \facettick & $14.06\std{0.11}$ & $7.11\std{0.03}$ & $14.41\std{0.11}$ & $7.68\std{0.03}$ & $8.58\std{0.13}$ & $4.14\std{0.04}$ & $9.60\std{0.16}$ & $3.95\std{0.08}$\\
\midrule
\multicolumn{12}{@{}l}{\textit{Encoder direction and recency controls}}\\
Causal encoder & -- & -- & -- & $12.38\std{0.11}$ & $6.42\std{0.09}$ & $12.58\std{0.07}$ & $6.84\std{0.05}$ & $7.12\std{0.01}$ & $3.50\std{0.03}$ & $8.99\std{0.10}$ & $3.64\std{0.05}$\\
Causal FacetRec & \facettick & \facettick & \facettick & $13.95\std{0.04}$ & $7.06\std{0.04}$ & $14.52\std{0.20}$ & $7.72\std{0.10}$ & $8.51\std{0.11}$ & $4.10\std{0.08}$ & $9.58\std{0.12}$ & $3.96\std{0.04}$\\
Contextual recency & \facettick & \facettick & \facettick & $14.03\std{0.13}$ & $7.11\std{0.12}$ & $14.42\std{0.30}$ & $7.62\std{0.21}$ & $8.52\std{0.18}$ & $4.11\std{0.09}$ & $9.65\std{0.12}$ & $4.01\std{0.01}$\\
Contextual age kernels & \facettick & \facettick & \facettick & $14.08\std{0.07}$ & $7.12\std{0.09}$ & $14.44\std{0.27}$ & $7.63\std{0.19}$ & $8.52\std{0.18}$ & $4.13\std{0.09}$ & $9.68\std{0.10}$ & $4.03\std{0.06}$\\
\bottomrule
\end{tabular*}

\end{table*}

\paragraph{Datasets and evaluation.}
We evaluate Amazon Beauty, Toys and Games, Sports and Outdoors,
and Yelp2018 \citep{mcauley2015amazon}; Table~\ref{tab:datasets}
summarizes their unique user--item sequences. The last interaction
is the test target, the penultimate is the validation target, and
earlier interactions form the training data. Full-catalog evaluation
masks padding and all previously observed items, avoiding
sampled-candidate dependence \citep{krichene2020sampled}.
We report Hit@$k$ and NDCG@$k$ in percent for $k\in\{10,20\}$;
with one relevant target, Hit equals Recall. Validation Hit@20 selects
checkpoints. Tables give three-seed means and sample standard
deviations; H@20 and N@20 abbreviate Hit@20 and NDCG@20.
Underlines mark the best baseline for each dataset and evaluation metric.

\paragraph{Comparison models.}
The comparison spans attention encoders SASRec and BERT4Rec;
multi-interest MIND, ComiRec-SA, and SINE; facet-aware FAME;
recurrent LRURec; augmentation approaches
BASRec and TTA4SR; enhanced Transformer eSASRec; and generative
recommenders DiffuRec, ADRec, FMRec, FAVE, ConFM, and PreDiff
\citep{kang2018sasrec,sun2019bert4rec,li2019mind,cen2020comirec,tan2021sine,liu2025fame,yue2024lrurec,dang2025basrec,dang2025tta4sr,tikhonovich2025esasrec,li2024diffurec,chen2025adrec,liu2025fmrec,shi2026fave,jin2026confm,chen2026prediff}.
All models use the same sequence splits and full-catalog evaluation,
with their respective training recipes. Appendix~\ref{app:baselines}
details the reproduction settings for the baseline implementations.

\paragraph{Matched control.}
Our architectural control is a two-layer bidirectional Transformer
whose last historical state scores the shared item table. It and all
controlled readouts share \method's embedding width, input windows,
immediate next-item labels, full-catalog cross-entropy objective, and
optimization settings. Each model is trained from scratch, isolating
the effect of preference readout and composition.
Appendix~\ref{app:training} specifies training.

\begin{table}[!tbp]
  \centering\small
  \setlength{\tabcolsep}{2.4pt}
  \caption{Model size and prediction cost on Beauty.}
  \label{tab:efficiency}
  \begin{tabular*}{\columnwidth}{@{\extracolsep{\fill}}lrrrr@{}}
\toprule
 & Params & MFLOPs & \multicolumn{2}{c}{Latency}\\
\cmidrule(lr){4-5}
Model & (M) & $B=512$ & $B=1$ & $B=512$\\
 & & & (ms) & ($\mu$s/user)\\
\midrule
SASRec & 0.64 & 5.21 & 1.11 & 3.51\\
BERT4Rec & 0.89 & 13.07 & 1.07 & 4.34\\
ComiRec-SA & 0.80 & 7.96 & 0.58 & 1.61\\
eSASRec & 4.29 & 126.72 & 0.84 & 7.30\\
ADRec & 2.47 & 1804.62 & 57.84 & 310.62\\
DiffuRec & 2.58 & 2691.91 & 93.51 & 1824.59\\
FMRec & 28.49 & 4077.80 & 83.34 & 1708.87\\
FAVE & 28.94 & 139.18 & 3.82 & 60.30\\
PreDiff & 0.49 & 59.15 & 26.08 & 63.27\\
\midrule
Matched encoder & 0.84 & 9.38 & 1.95 & 4.00\\
\textbf{FacetRec} & 0.84 & 7.96 & 3.47 & 7.43\\
\bottomrule
\end{tabular*}

\end{table}

\subsection{Recommendation Quality}
\label{sec:overall}

\method\ achieves the highest Hit@20 and NDCG@20 across the four
datasets in Table~\ref{tab:overall}. Relative to the strongest
baseline in each column, gains reach 17.93\% and 18.47\%,
respectively. Against the evaluated PreDiff configurations, Hit@20
improves by 7.87\%--18.57\% and NDCG@20 by 7.14\%--21.18\%.
These gains use a deterministic prediction path that carries
complementary preferences from item-ID histories into catalog scoring.

The benefits extend across distinct baseline designs. On Beauty,
\method\ reaches 14.13\% Hit@20 and 7.16\% NDCG@20, compared with
12.32\% and 6.41\% for FMRec and 12.08\% and 6.26\% for FAVE.
On Yelp, the compact width-64 model achieves 9.64\% Hit@20 and
4.01\% NDCG@20, compared with 9.38\% and 3.90\% for eSASRec.

\subsection{Ablation Study}
\label{sec:matched}
\label{sec:ablations}

Table~\ref{tab:ablations} identifies complementary queries and
candidate-level composition as the architecture's principal sources
of ranking improvement. Q denotes dual-query readout, C competitive
allocation, and S log-sum-exp score composition. The upper panel
builds the model progressively, averaging facet vectors whenever S
is absent. Dual queries raise Beauty Hit@20 from 12.34\% to 13.41\%
and Sports Hit@20 from 7.10\% to 8.09\%. Adding score composition
to the competitive readout then raises these values from 13.49\%
to 14.13\% and from 8.12\% to 8.70\%. Across all four datasets,
the complete architecture improves Hit@20 by 6.98\%--22.44\% and
NDCG@20 by 8.95\%--20.37\% over the matched encoder, using the same
labels, objective, width, and optimization.

The replacement controls expose why the two views matter. Sharing
the latest-state anchor gives 12.31\% Hit@20 on Beauty and 7.12\%
on Sports; max-score fusion gives 13.66\% and 8.45\%, compared
with 14.13\% and 8.70\% for the full model. Independent attention
retains both anchors, shared projections, age biases, and composition,
replacing Eqs.~\eqref{eq:responsibility}--\eqref{eq:allocation} with
per-query historical softmax. Competition improves both metrics
over this control on every dataset: Yelp rises from 9.43\% to
9.64\% Hit@20 and from 3.90\% to 4.01\% NDCG@20. The variant
without recency reaches 9.60\% Hit@20 and 3.95\% NDCG@20 on Yelp.

Causal FacetRec improves on the causal encoder across all four
datasets, with Yelp Hit@20 rising from 8.99\% to 9.58\%.
Contextual age kernels slightly improve both metrics on Yelp,
reaching 9.68\% Hit@20 and 4.03\% NDCG@20. The fixed recency
bias scores higher on the three Amazon datasets. Appendix~\ref{app:review-controls}
details these controls and reports query, window, and objective comparisons.

\subsection{Model Size and Prediction Cost}
\label{sec:efficiency}

\method\ combines 0.84M parameters with 7.96 MFLOPs per user at
batch size 512 (Table~\ref{tab:efficiency}), compared with 4.29M
and 126.72 MFLOPs for eSASRec, and 28.94M and 139.18 MFLOPs for
FAVE. The final-layer readout adds 132 stored parameters to the
matched encoder and reduces measured matrix and attention arithmetic
by 15.18\%, updating two queries against shared historical memory.
Batched latency is 7.43 microseconds per user, compared with
7.30 for eSASRec and 60.30 for FAVE. Thus, complementary
catalog scoring retains a compact prediction path.

All models are measured with the same history window, catalog,
hardware, and precision. Latency covers history encoding, catalog
scoring, observed-item masking, and top-20 selection. Batch-one and
batched costs reveal the amortization of catalog-wide work under a
common measurement scope, detailed in Appendix~\ref{app:profiling}.

\begin{figure*}[!t]
  \centering
  \includegraphics[width=0.75\textwidth]{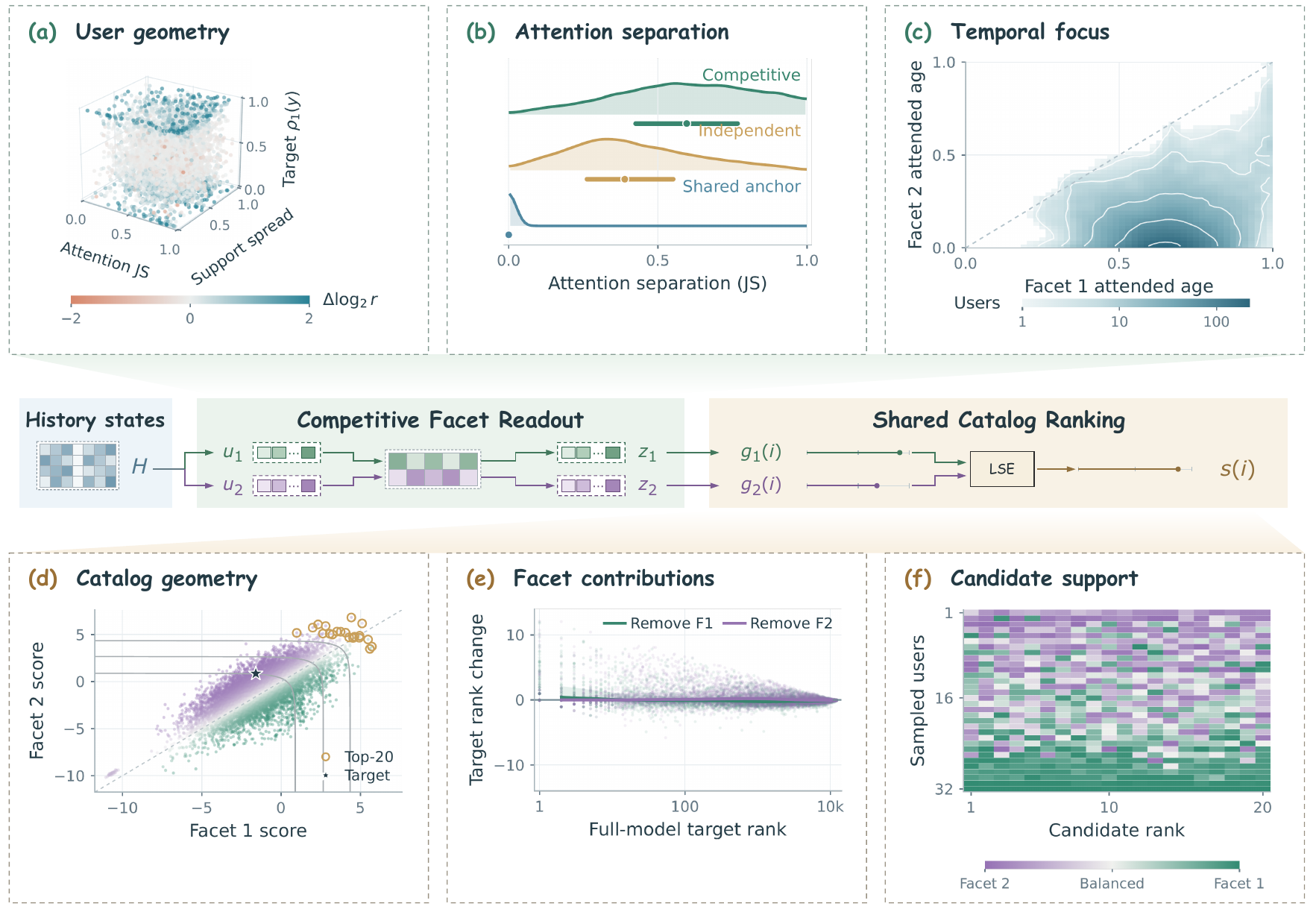}
  \caption{Module-specific behavior: competitive facet readout (a--c) and shared catalog ranking (d--f).}
  \Description{A central module flow connects contextual history states to competitive facet readout and shared catalog ranking. The upper green group contains user geometry, attention separation and temporal focus; the lower gold group contains candidate score geometry, facet-removal responses and candidate support.}
  \label{fig:facet-behavior}
\end{figure*}

\subsection{Facet Behavior and Sensitivity}
\label{sec:mechanism}

\begin{figure*}[!t]
  \begin{minipage}[t]{\columnwidth}
    \centering
    \includegraphics[width=0.85\linewidth]{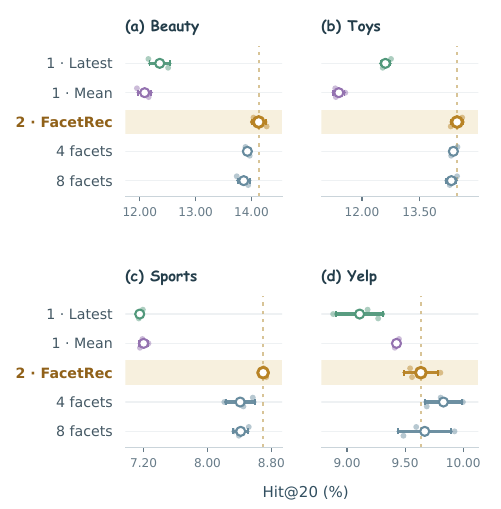}
    \caption{Sensitivity to facet count $K$.}
    \Description{Four panels compare one latest-state facet, one history-mean facet, and two, four, or eight facets. Gold marks the main model. Small points show seed scores; hollow circles and bars show means and sample standard deviations.}
    \label{fig:facet-count}
  \end{minipage}\hfill
  \begin{minipage}[t]{\columnwidth}
    \centering
    \includegraphics[width=0.85\linewidth]{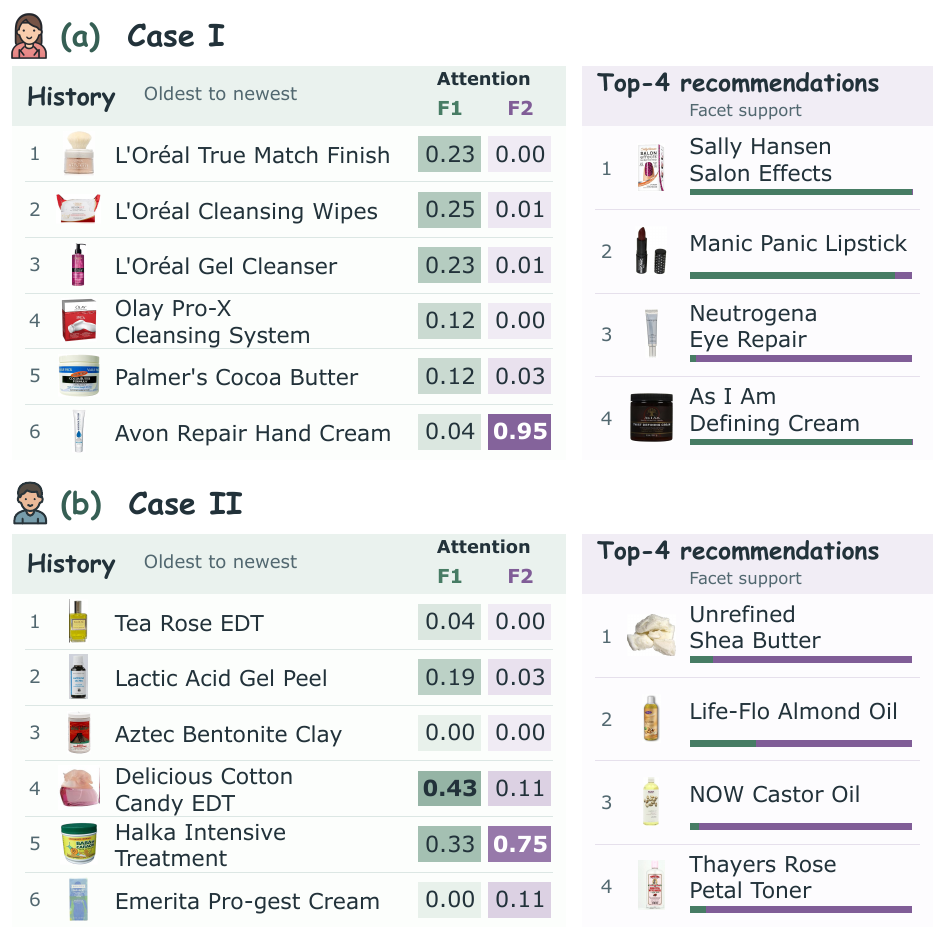}
    \caption{Historical attention and candidate support.}
    \Description{Two named Beauty validation histories show historical attention and top-four recommendation support from the two facets.}
    \label{fig:named-cases}
  \end{minipage}
\end{figure*}

Figure~\ref{fig:facet-behavior} links the modules in
Figure~\ref{fig:framework} to user-level behavior. The upper group
examines competitive readout. In panel (b), normalized attention
separation averages 0.59 for \method, 0.43 for independent
attention, and below 0.01 for shared anchors across three Beauty seeds.
Separation is normalized Jensen--Shannon divergence. Panel (c)
shows attention-weighted event age, from zero (latest) to one
(oldest), revealing learned temporal focus. Panel (a) relates
readout and ranking through separation, twice the standard deviation of
$\rho_1(i)$ over top-20 candidates, and target responsibility
$\rho_1(y)$. Color shows
$\Delta\log_2 r=\frac12(\log_2 r_1+\log_2 r_2)-\log_2 r_{\mathrm{full}}$,
where $r_1,r_2$ are individual-facet target ranks. Positive values
indicate gains over their geometric mean. Appendix~\ref{app:mechanism}
specifies sampling and visualization conventions.

Both queries read the same contextual memory. Distinct anchors
provide the initial contrast that competition develops, linking the
separation distributions to Proposition~\ref{prop:allocation}.
The anchor construction allows learned temporal roles: a latest-state
query can select earlier evidence, and a mean-state query can
emphasize recent interactions when they support candidate ranking.

The lower group examines shared catalog ranking. Panel (d) shows
every unseen candidate for one validation history. Coordinates are $(g_1,g_2)$,
color is $\rho_1(i)$, contours indicate equal composed scores,
gold rings mark the top-20, and a star marks the target. Panel (f)
shows how facet responsibilities vary within users' top-20 lists.
In the Beauty seed-2026 model, 88.41\% of users have top-20 lists containing candidates dominated by each facet. Panel (e) removes each facet's score with the
checkpoint, attention, and states fixed. Its ordinate,
$\log_2(r_{\mathrm{remaining}}/r_{\mathrm{full}})$, is positive when
removal worsens target rank. These interventions connect differentiated
candidate support to changes in the final ranking.

The contours in panel (d) connect score combinations that yield
the same composed value: either facet can provide stronger support,
and agreement contributes through both. Responsibilities consequently
vary across items within one user's list. The intervention changes
only which facet scores enter composition, tracing their contribution
from fixed historical evidence to the resulting scores and catalog ranking.

A paired comparison of separately trained checkpoints complements these
fixed-state interventions. We align the same users and targets, and record
rank changes against independent attention alongside attention separation.
The resulting distribution distinguishes histories that gain from stronger
relative allocation from histories better served by shared evidence.
Its role is to test how competitive readout redistributes item support,
while the component table measures aggregate recommendation quality.

We examine readout capacity by training $K\in\{1,2,4,8\}$ facets with
the encoder, labels, loss, and optimization fixed. Single-facet models
use the latest-state and history-mean anchors separately; larger
readouts interpolate between these anchors without learned query
embeddings. Appendix~\ref{app:training} gives the initialization
and selection settings. Figure~\ref{fig:facet-count} shows individual seeds
as small dots and means with sample-standard-deviation intervals as
hollow circles and horizontal bars. The gold row marks the main
two-facet architecture. The highest mean Hit@20 occurs with two
facets on Amazon and four on Yelp. Thus, complementary views improve
ranking without requiring a large set of facets.

The two-facet model improves mean Hit@20 over either single-facet
construction on all four datasets. Larger readouts interpolate
between the same endpoints, with effects that depend on the domain.
The complementary endpoints give the main architecture a compact
readout whose benefit persists across domains.

\subsection{Case Study}
\label{sec:case-study}

Figure~\ref{fig:named-cases} traces two Beauty validation histories from
observed products to the final recommendations. The cases are selected
by a fixed user hash among six-item histories with available titles,
independently of prediction outcomes. Heatmaps show head-averaged
historical attention; bars show candidate-specific facet responsibilities
$\rho_1(i)$ and $\rho_2(i)$. Green and purple indicate the latest-state and
history-mean facets. Product titles are display labels; inference
uses only the observed item-ID sequence.

Case~I reveals flexible temporal focus: the latest-state facet gives
25.21\% attention to earlier cleansing wipes, while the history-mean
facet gives 94.72\% to the latest hand cream. The lipstick draws
92.43\% of its support from the first facet, and the eye-care
candidate draws 97.40\% from the second. Case~II shows shared
evidence: both facets retain the Halka treatment, with 75.09\%
attention from the history-mean facet. Thus, soft competition supports
distinct and shared evidence, and composition preserves its
candidate-specific contribution to the final ranking.

The anchor names describe their construction rather than a fixed
division into short- and long-term preferences. Case~I assigns the
strongest endpoint focus to the mean-state facet, illustrating how
contextual queries can learn temporal roles from the same history.
Case~II shows that competition can retain overlapping evidence.
Together, the examples trace how shared historical observations lead
to different facet contributions for candidates within one
recommendation list for the same user.

\section{Conclusion}

\method\ connects complementary historical evidence to candidate
ranking through history-derived queries, competitive allocation, and
facet-score composition. Its allocation identity and catalog-mixture
gradients characterize joint next-item learning. Across four datasets,
Hit@20 improves by 6.98\%--22.44\% over a matched Transformer,
while the Beauty readout adds 132 parameters and reduces measured
matrix and attention FLOPs by 15.18\%. These results establish
compact preference composition for accurate sequential recommendation.

\FloatBarrier
\appendix
\begin{table*}[t]
  \centering\small
  \setlength{\tabcolsep}{2pt}
  \caption{Query, window, and loss controls (\%). / indicates not applicable under the dataset-specific window design.}
  \label{tab:review-controls}
  \begin{tabular*}{\textwidth}{@{\extracolsep{\fill}}l*{8}{c}@{}}
\toprule
 & \multicolumn{2}{c}{Beauty} & \multicolumn{2}{c}{Toys} & \multicolumn{2}{c}{Sports} & \multicolumn{2}{c}{Yelp}\\
\cmidrule(lr){2-3}\cmidrule(lr){4-5}\cmidrule(lr){6-7}\cmidrule(lr){8-9}
Configuration & H@20 & N@20 & H@20 & N@20 & H@20 & N@20 & H@20 & N@20\\
\midrule
Dynamic queries (2) & $11.13\std{0.15}$ & $5.72\std{0.09}$ & $10.85\std{0.30}$ & $5.91\std{0.09}$ & $6.16\std{0.09}$ & $3.00\std{0.04}$ & $8.43\std{0.09}$ & $3.43\std{0.01}$\\
Dynamic queries (4) & $11.02\std{0.04}$ & $5.67\std{0.09}$ & $10.88\std{0.20}$ & $5.90\std{0.10}$ & $6.30\std{0.08}$ & $3.02\std{0.05}$ & $8.62\std{0.07}$ & $3.49\std{0.00}$\\
Learned queries (2) & $11.06\std{0.17}$ & $5.15\std{0.14}$ & $10.70\std{0.22}$ & $5.17\std{0.13}$ & $6.39\std{0.16}$ & $2.85\std{0.08}$ & $9.93\std{0.15}$ & $4.01\std{0.03}$\\
Learned queries (4) & $11.06\std{0.08}$ & $5.22\std{0.08}$ & $11.14\std{0.05}$ & $5.38\std{0.08}$ & $6.50\std{0.09}$ & $2.91\std{0.05}$ & $9.79\std{0.06}$ & $3.96\std{0.03}$\\
Encoder, window 100 & $12.39\std{0.03}$ & $6.46\std{0.06}$ & $12.57\std{0.07}$ & $6.80\std{0.03}$ & $7.14\std{0.17}$ & $3.52\std{0.06}$ & $8.98\std{0.13}$ & $3.67\std{0.06}$\\
FacetRec, window 100 & $14.00\std{0.11}$ & $7.10\std{0.10}$ & $14.54\std{0.17}$ & $7.72\std{0.13}$ & $8.71\std{0.05}$ & $4.22\std{0.03}$ & $9.71\std{0.23}$ & $4.03\std{0.06}$\\
Encoder, window 200 & $12.34\std{0.13}$ & $6.42\std{0.05}$ & $12.55\std{0.04}$ & $6.84\std{0.02}$ & $7.20\std{0.02}$ & $3.55\std{0.03}$ & $9.01\std{0.18}$ & $3.68\std{0.09}$\\
FacetRec, window 200 & $13.85\std{0.22}$ & $7.02\std{0.13}$ & $14.46\std{0.15}$ & $7.67\std{0.07}$ & $8.61\std{0.14}$ & $4.15\std{0.03}$ & $9.64\std{0.15}$ & $4.01\std{0.08}$\\
Encoder, window 25 & $12.33\std{0.15}$ & $6.43\std{0.11}$ & $12.66\std{0.23}$ & $6.88\std{0.09}$ & $7.15\std{0.06}$ & $3.53\std{0.05}$ & / & /\\
FacetRec, window 25 & $13.92\std{0.22}$ & $7.03\std{0.12}$ & $14.52\std{0.26}$ & $7.71\std{0.08}$ & $8.53\std{0.02}$ & $4.11\std{0.03}$ & / & /\\
Encoder, window 400 & / & / & / & / & / & / & $9.04\std{0.11}$ & $3.67\std{0.03}$\\
FacetRec, window 400 & / & / & / & / & / & / & $9.78\std{0.13}$ & $4.04\std{0.03}$\\
Encoder, window 50 & $12.34\std{0.11}$ & $6.41\std{0.08}$ & $12.64\std{0.04}$ & $6.83\std{0.04}$ & $7.10\std{0.07}$ & $3.49\std{0.01}$ & $9.04\std{0.14}$ & $3.70\std{0.08}$\\
FacetRec, window 50 & $14.13\std{0.13}$ & $7.16\std{0.16}$ & $14.48\std{0.15}$ & $7.66\std{0.09}$ & $8.70\std{0.04}$ & $4.21\std{0.04}$ & $9.75\std{0.08}$ & $4.03\std{0.05}$\\
\midrule
SASRec + full CE & $12.04\std{0.18}$ & $6.17\std{0.05}$ & $12.35\std{0.22}$ & $6.62\std{0.10}$ & $7.44\std{0.16}$ & $3.62\std{0.05}$ & $9.32\std{0.07}$ & $3.82\std{0.02}$\\
ComiRec-SA + full CE & $10.13\std{0.16}$ & $4.64\std{0.04}$ & $9.46\std{0.11}$ & $4.61\std{0.08}$ & $5.83\std{0.06}$ & $2.57\std{0.05}$ & $5.82\std{0.33}$ & $2.27\std{0.12}$\\
MIND + full CE & $6.16\std{0.08}$ & $2.73\std{0.06}$ & $5.03\std{0.24}$ & $2.40\std{0.07}$ & $3.48\std{0.12}$ & $1.51\std{0.04}$ & $6.14\std{0.15}$ & $2.46\std{0.06}$\\
SINE + full CE & $10.16\std{0.15}$ & $4.64\std{0.06}$ & $9.05\std{0.59}$ & $4.44\std{0.34}$ & $6.26\std{0.16}$ & $2.82\std{0.05}$ & $7.91\std{0.04}$ & $3.21\std{0.03}$\\
\midrule
FacetRec + SCE & $13.36\std{0.12}$ & $6.71\std{0.01}$ & $13.92\std{0.30}$ & $7.32\std{0.15}$ & $8.30\std{0.14}$ & $4.03\std{0.05}$ & $9.55\std{0.04}$ & $3.97\std{0.05}$\\
\bottomrule
\end{tabular*}

\end{table*}
\section{Implementation and Reproducibility}
\label{app:implementation}

\subsection{Model and Training Settings}
\label{app:training}

The shared configuration uses two width-64 layers, two heads, GELU
inner width 128, dropout 0.4, and tied item embeddings. History windows
are 50 on Amazon and 200 on Yelp. Each epoch shuffles all training
prefix--target pairs in the chronological split.

AdamW \citep{loshchilov2019adamw} trains from scratch with learning
rate $5\times10^{-4}$, zero weight decay, batch size 512, and gradient
clipping at 1. Validation Hit@20 is checked at epoch one, every four
epochs, and the final epoch. Training stops after six checks without
improvement or 100 epochs. The three seeds are 2026, 2027, and 2028.
Training uses A800 and RTX 4090 GPUs. Code is available on \CodeLink.

Attention dropout shares masks across queries within a head and
residual dropout shares masks across facets. Evaluation disables
dropout. For $K\ge2$, anchors interpolate evenly between the latest
state and history mean. Within each head, the recency coefficients
start at evenly spaced values from $-0.5$ to $0$.

\subsection{Baseline Implementations}
\label{app:baselines}

SASRec uses two width-50 layers, one head, and sampled BCE.
BERT4Rec uses masked item prediction. LRURec uses two width-64
recurrent blocks with shifted-sequence cross-entropy. Our PyTorch
ComiRec-SA port keeps four width-64 interests, hard target-aware
selection, and 1,280 log-uniform sampled-softmax candidates.
Prefixes start at position one. At test time, each item takes the
maximum score across its four interests.

BASRec and TTA4SR augment SASRec during training and evaluation,
respectively. On Toys they use Sports and Beauty settings,
respectively. eSASRec uses width-256 LiGR with 256 negatives and
applies Beauty's profile with a 200-item window to Yelp. PreDiff
uses width 32 and 32 denoising steps, with its Beauty configuration
also applied to Sports and Yelp. ConFM uses the published
contrastive flow-matching formulation.

\subsection{Evaluation and Aggregation}
\label{app:evaluation}

For target rank $r$, per-user Hit@$k$ is $\mathbf 1\{r\le k\}$
and NDCG@$k$ is $\mathbf 1\{r\le k\}/\log_2(r+1)$.
We scale user averages by 100 before computing the three-seed
mean and sample standard deviation.

\subsection{Efficiency Measurement Protocol}
\label{app:profiling}

Timing uses an idle RTX 4090 in FP32 with TF32 off, 50 history
positions, and 12,101 items. Checkpoints use seed 2026, except
eSASRec's 2028. ComiRec-SA uses full-CE weights. Counting shared
weights once gives 844,932 parameters for \method\ and 844,800 for
the encoder. The extra 132 comprise 128 query offsets ($d\times2$
at $(0,1)$) and four head--facet recency coefficients.

FLOPs cover matrix, convolution, attention, and catalog arithmetic
over all steps, excluding elementwise work and indexing. A multiply-add
counts as two operations. Latency is the median of 31 GPU-resident
calls after ten warm-ups. PreDiff uses 850.72 MFLOPs per user at
batch one and 59.15 at batch 512 by amortizing the catalog projection
across users in a batch.

\subsection{Mechanism Analysis Protocol}
\label{app:mechanism}

Figure~\ref{fig:facet-behavior} uses Beauty seed 2026 and reports
three-seed mean separation. For histories with at least two events,
separation is head-averaged Jensen--Shannon divergence divided by
$\log 2$. Densities share bandwidth and peak height. Temporal density
averages attention-weighted relative ages across heads.

Panels (a,e) share 5,000 uniformly sampled test users. Color in (a)
clips at $\pm2$. Panel (e) shows population medians and interquartile
ranges within rank bins. A fixed hash chooses the validation map
user. Panel (f) sorts 32 uniform test users by mean support
while preserving the order of candidate items.

Facet removal holds states and attention fixed. It recomputes
target ranks using each facet and the composed scores with the
same next-item targets and full-catalog masks.

\subsection{Query, Temporal, and Objective Controls}
\label{app:review-controls}

Learned queries use two or four trainable vectors. Dynamic queries add
history-conditioned offsets. Causal controls mask future positions.
Contextual recency uses a zero-initialized state-to-age map, and the
kernel variant mixes log, square-root, and linear ages. History-derived
anchors lead on Amazon. On Yelp, two learned queries achieve
9.93\% Hit@20, compared with 9.64\% for the history-derived query anchors.

MIND and SINE use released routing with profiles selected by validation
Hit@20. FAME uses SASRec pretraining and expert score gating. Exact
chunking matches dense CE within roundoff. Full CE improves SASRec and
ComiRec-SA on all four datasets. SCE scores sampled items with both
facets and lowers both metrics relative to exact CE on all four datasets.

\FloatBarrier
\bibliographystyle{ACM-Reference-Format}
\bibliography{references}

@inproceedings{li2017narm,
  title = {{Neural Attentive Session-based Recommendation}},
  author = {Li, Jing and Ren, Pengjie and Chen, Zhumin and Ren, Zhaochun and Lian, Tao and Ma, Jun},
  booktitle = {Proceedings of the 2017 ACM on Conference on Information and Knowledge Management},
  year = {2017},
  pages = {1419--1428},
  doi = {10.1145/3132847.3132926}
}

@inproceedings{liu2018stamp,
  title = {{STAMP: Short-Term Attention/Memory Priority Model for Session-based Recommendation}},
  author = {Liu, Qiao and Zeng, Yifu and Mokhosi, Refuoe and Zhang, Haibin},
  booktitle = {Proceedings of the 24th ACM SIGKDD International Conference on Knowledge Discovery \& Data Mining},
  year = {2018},
  pages = {1831--1839},
  doi = {10.1145/3219819.3219950}
}

@inproceedings{lv2019sdm,
  title = {{SDM: Sequential Deep Matching Model for Online Large-scale Recommender System}},
  author = {Lv, Fuyu and Jin, Taiwei and Yu, Changlong and Sun, Fei and Lin, Quan and Yang, Keping and Ng, Wilfred},
  booktitle = {Proceedings of the 28th ACM International Conference on Information and Knowledge Management},
  year = {2019},
  pages = {2635--2643},
  doi = {10.1145/3357384.3357818}
}

@inproceedings{yu2019slirec,
  title = {{Adaptive User Modeling with Long and Short-Term Preferences for Personalized Recommendation}},
  author = {Yu, Zeping and Lian, Jianxun and Mahmoody, Ahmad and Liu, Gongshen and Xie, Xing},
  booktitle = {Proceedings of the Twenty-Eighth International Joint Conference on Artificial Intelligence},
  year = {2019},
  pages = {4213--4219},
  doi = {10.24963/ijcai.2019/585}
}

@inproceedings{zheng2022clsr,
  title = {{Disentangling Long and Short-Term Interests for Recommendation}},
  author = {Zheng, Yu and Gao, Chen and Chang, Jianxin and Niu, Yanan and Song, Yang and Jin, Depeng and Li, Yong},
  booktitle = {Proceedings of the ACM Web Conference 2022},
  year = {2022},
  pages = {2256--2267},
  doi = {10.1145/3485447.3512098}
}

@inproceedings{yue2024lrurec,
  title = {{Linear Recurrent Units for Sequential Recommendation}},
  author = {Yue, Zhenrui and Wang, Yueqi and He, Zhankui and Zeng, Huimin and McAuley, Julian and Wang, Dong},
  booktitle = {Proceedings of the 17th ACM International Conference on Web Search and Data Mining},
  year = {2024},
  pages = {930--938},
  doi = {10.1145/3616855.3635760}
}

@inproceedings{dang2025basrec,
  title = {{Augmenting Sequential Recommendation with Balanced Relevance and Diversity}},
  author = {Dang, Yizhou and Zhang, Jiahui and Liu, Yuting and Yang, Enneng and Liang, Yuliang and Guo, Guibing and Zhao, Jianzhe and Wang, Xingwei},
  booktitle = {Proceedings of the AAAI Conference on Artificial Intelligence},
  year = {2025},
  volume = {39},
  number = {11},
  pages = {11563--11571}
}

@inproceedings{dang2025tta4sr,
  title = {{Data Augmentation as Free Lunch: Exploring the Test-Time Augmentation for Sequential Recommendation}},
  author = {Dang, Yizhou and Liu, Yuting and Yang, Enneng and Huang, Minhan and Guo, Guibing and Zhao, Jianzhe and Wang, Xingwei},
  booktitle = {Proceedings of the 48th International ACM SIGIR Conference on Research and Development in Information Retrieval},
  year = {2025},
  pages = {1466--1475}
}

@inproceedings{jin2026confm,
  title = {{Contrastive Flow Matching for Sequential Recommendation}},
  author = {Jin, Wangyu and Xue, Yang and Xia, Wenwen and He, Hongliang and Liu, Guanfeng and Zhao, Pengpeng},
  booktitle = {Proceedings of the Thirty-Fifth International Joint Conference on Artificial Intelligence},
  year = {2026},
  pages = {2744--2752},
  doi = {10.24963/ijcai.2026/305}
}

@inproceedings{vaswani2017attention,
  title = {{Attention Is All You Need}},
  author = {Vaswani, Ashish and Shazeer, Noam and Parmar, Niki and Uszkoreit, Jakob and Jones, Llion and Gomez, Aidan N. and Kaiser, {Ł}ukasz and Polosukhin, Illia},
  booktitle = {Advances in Neural Information Processing Systems},
  volume = {30},
  year = {2017}
}

@article{ba2016layernorm,
  title = {{Layer Normalization}},
  author = {Ba, Jimmy Lei and Kiros, Jamie Ryan and Hinton, Geoffrey E.},
  journal = {arXiv preprint arXiv:1607.06450},
  year = {2016}
}

@inproceedings{loshchilov2019adamw,
  title = {{Decoupled Weight Decay Regularization}},
  author = {Loshchilov, Ilya and Hutter, Frank},
  booktitle = {International Conference on Learning Representations},
  year = {2019}
}

@inproceedings{li2019mind,
  title = {{Multi-Interest Network with Dynamic Routing for Recommendation at Tmall}},
  author = {Li, Chao and Liu, Zhiyuan and Wu, Mengmeng and Xu, Yuchi and Zhao, Huan and Huang, Pipei and Kang, Guoliang and Chen, Qiwei and Li, Wei and Lee, Dik Lun},
  booktitle = {Proceedings of CIKM 2019},
  pages = {2615--2623},
  year = {2019},
  doi = {10.1145/3357384.3357814}
}

@inproceedings{cen2020comirec,
  title = {{Controllable Multi-Interest Framework for Recommendation}},
  author = {Cen, Yukuo and Zhang, Jianwei and Zou, Xu and Zhou, Chang and Yang, Hongxia and Tang, Jie},
  booktitle = {Proceedings of the 26th ACM SIGKDD International Conference on Knowledge Discovery and Data Mining},
  year = {2020},
  doi = {10.1145/3394486.3403344}
}

@inproceedings{tan2021sine,
  title = {{Sparse-Interest Network for Sequential Recommendation}},
  author = {Tan, Qiaoyu and Zhang, Jianwei and Yao, Jiangchao and Liu, Ninghao and Zhou, Jingren and Yang, Hongxia and Hu, Xia},
  booktitle = {Proceedings of the Fourteenth ACM International Conference on Web Search and Data Mining},
  year = {2021},
  pages = {598--606},
  doi = {10.1145/3437963.3441811}
}

@inproceedings{lee2019settransformer,
  title = {{Set Transformer: A Framework for Attention-based Permutation-Invariant Neural Networks}},
  author = {Lee, Juho and Lee, Yoonho and Kim, Jungtaek and Kosiorek, Adam and Choi, Seungjin and Teh, Yee Whye},
  booktitle = {Proceedings of the 36th International Conference on Machine Learning},
  year = {2019},
  volume = {97},
  pages = {3744--3753},
  publisher = {PMLR}
}

@inproceedings{locatello2020slotattention,
  title = {{Object-Centric Learning with Slot Attention}},
  author = {Locatello, Francesco and Weissenborn, Dirk and Unterthiner, Thomas and Mahendran, Aravindh and Heigold, Georg and Uszkoreit, Jakob and Dosovitskiy, Alexey and Kipf, Thomas},
  booktitle = {Advances in Neural Information Processing Systems},
  volume = {33},
  year = {2020}
}

@inproceedings{du2023fearec,
  title = {{Frequency Enhanced Hybrid Attention Network for Sequential Recommendation}},
  author = {Du, Xinyu and Yuan, Huanhuan and Zhao, Pengpeng and Qu, Jianfeng and Zhuang, Fuzhen and Liu, Guanfeng and Liu, Yanchi and Sheng, Victor S.},
  booktitle = {Proceedings of the 46th International ACM SIGIR Conference on Research and Development in Information Retrieval},
  year = {2023},
  pages = {78--88},
  doi = {10.1145/3539618.3591689}
}

@inproceedings{tikhonovich2025esasrec,
  title = {{eSASRec: Enhancing Transformer-based Recommendations in a Modular Fashion}},
  author = {Tikhonovich, Daria and Zelinskiy, Nikita and Petrov, Aleksandr V. and Spirina, Mayya and Semenov, Andrei and Savchenko, Andrey V. and Kuliev, Sergei},
  booktitle = {Proceedings of the Nineteenth ACM Conference on Recommender Systems},
  year = {2025},
  pages = {1175--1180},
  doi = {10.1145/3705328.3759317}
}

@inproceedings{krichene2020sampled,
  title = {{On Sampled Metrics for Item Recommendation}},
  author = {Krichene, Walid and Rendle, Steffen},
  booktitle = {Proceedings of the 26th ACM SIGKDD International Conference on Knowledge Discovery and Data Mining},
  year = {2020},
  pages = {1748--1757},
  doi = {10.1145/3394486.3403226}
}

@inproceedings{chen2025adrec,
  title = {{Unlocking the Power of Diffusion Models in Sequential Recommendation: A Simple and Effective Approach}},
  author = {Jialei Chen and Yuanbo Xu and Yiheng Jiang},
  year = {2025},
  booktitle = {Proceedings of the 31st ACM SIGKDD Conference on Knowledge Discovery and Data Mining V.2},
  pages = {155--166},
  doi = {10.1145/3711896.3737172},
}

@inproceedings{chen2026prediff,
  title = {{PreDiff: Sequential Recommendation by Denoising Preference Distributions}},
  author = {Chen, Yaoqi and Zhang, Jianjin and Chen, Qi and Han, Weihao and Wang, Yujing and Sun, Hao},
  booktitle = {Advances in Neural Information Processing Systems},
  year = {2026},
}

@inproceedings{hidasi2016gru4rec,
  title = {{Session-based Recommendations with Recurrent Neural Networks}},
  author = {Bal{\'a}zs Hidasi and Alexandros Karatzoglou and Linas Baltrunas and Domonkos Tikk},
  year = {2016},
  booktitle = {International Conference on Learning Representations},
}

@inproceedings{kang2018sasrec,
  title = {{Self-Attentive Sequential Recommendation}},
  author = {Wang-Cheng Kang and Julian McAuley},
  year = {2018},
  booktitle = {IEEE International Conference on Data Mining},
  pages = {197--206},
  doi = {10.1109/icdm.2018.00035},
}

@article{li2024diffurec,
  title = {{DiffuRec: A Diffusion Model for Sequential Recommendation}},
  author = {Li, Zihao and Sun, Aixin and Li, Chenliang},
  year = {2024},
  journal = {ACM Transactions on Information Systems},
  doi = {10.1145/3631116},
  pages = {1--28},
  volume = {42},
  number = {3},
}

@inproceedings{liu2025fmrec,
  title = {{Flow Matching Based Sequential Recommender Model}},
  author = {Liu, Feng and Zou, Lixin and Zhao, Xiangyu and Tang, Min and Dong, Liming and Luo, Dan and Luo, Xiangyang and Li, Chenliang},
  booktitle = {Proceedings of the Thirty-Fourth International Joint Conference on Artificial Intelligence},
  year = {2025},
  pages = {3108--3116},
  doi = {10.24963/ijcai.2025/346},
}

@inproceedings{mcauley2015amazon,
  title = {{Image-based Recommendations on Styles and Substitutes}},
  author = {McAuley, Julian and Targett, Christopher and Shi, Qinfeng and van den Hengel, Anton},
  booktitle = {Proceedings of the 38th International ACM SIGIR Conference on Research and Development in Information Retrieval},
  year = {2015},
}

@inproceedings{qiu2022duorec,
  title = {{Contrastive Learning for Representation Degeneration Problem in Sequential Recommendation}},
  author = {Qiu, Ruihong and Huang, Zi and Yin, Hongzhi and Wang, Zijian},
  year = {2022},
  booktitle = {Proceedings of the Fifteenth ACM International Conference on Web Search and Data Mining},
  doi = {10.1145/3488560.3498433},
  pages = {813--823},
}

@inproceedings{shi2026fave,
  title = {{FAVE: Flow-based Average Velocity Establishment for Sequential Recommendation}},
  author = {Shi, Ke and Zhang, Yao and Guo, Feng and Zhang, Jinyuan and Zhang, JunShuo and Gao, Shen and Shang, Shuo},
  booktitle = {Proceedings of the 49th International ACM SIGIR Conference on Research and Development in Information Retrieval},
  year = {2026},
  pages = {1633--1643},
  publisher = {ACM},
  doi = {10.1145/3805712.3809653},
}

@inproceedings{sun2019bert4rec,
  title = {{BERT4Rec: Sequential Recommendation with Bidirectional Encoder Representations from Transformer}},
  author = {Fei Sun and Jun Liu and Jian Wu and Changhua Pei and Xiao Lin and Wenwu Ou and Peng Jiang},
  year = {2019},
  booktitle = {Proceedings of the 28th ACM International Conference on Information and Knowledge Management},
  pages = {1441--1450},
}

@inproceedings{tang2018caser,
  title = {{Personalized Top-N Sequential Recommendation via Convolutional Sequence Embedding}},
  author = {Jiaxi Tang and Ke Wang},
  year = {2018},
  booktitle = {Proceedings of the Eleventh ACM International Conference on Web Search and Data Mining},
  pages = {565--573},
}

@inproceedings{xie2022cl4srec,
  title = {{Contrastive Learning for Sequential Recommendation}},
  author = {Xie, Xu and Sun, Fei and Liu, Zhaoyang and Wu, Shiwen and Gao, Jinyang and Zhang, Jiandong and Ding, Bolin and Cui, Bin},
  year = {2022},
  booktitle = {2022 IEEE 38th International Conference on Data Engineering (ICDE)},
  doi = {10.1109/ICDE53745.2022.00099},
  pages = {1259--1273},
}

@inproceedings{zhou2020s3rec,
  title = {{S3-Rec: Self-Supervised Learning for Sequential Recommendation with Mutual Information Maximization}},
  author = {Zhou, Kun and Wang, Hui and Zhao, Wayne Xin and Zhu, Yutao and Wang, Sirui and Zhang, Fuzheng and Wang, Zhongyuan and Wen, Ji-Rong},
  year = {2020},
  booktitle = {Proceedings of the 29th ACM International Conference on Information \& Knowledge Management},
  doi = {10.1145/3340531.3411954},
  pages = {1893--1902},
}

@inproceedings{zhou2022fmlprec,
  title = {{Filter-enhanced MLP is All You Need for Sequential Recommendation}},
  author = {Zhou, Kun and Yu, Hui and Zhao, Wayne Xin and Wen, Ji-Rong},
  year = {2022},
  booktitle = {Proceedings of the ACM Web Conference 2022},
  doi = {10.1145/3485447.3512111},
  pages = {2388--2399},
}

@article{tang2026rearec,
  author = {Tang, Jiakai and Dai, Sunhao and Shi, Teng and Xu, Jun and Chen, Xu and Chen, Wen and Wu, Jian and Jiang, Yuning},
  title = {Think Before Recommend: Unleashing the Latent Reasoning Power for Sequential Recommendation},
  journal = {IEEE Transactions on Knowledge and Data Engineering},
  year = {2026},
  volume = {38},
  number = {9},
  pages = {6226--6239},
  doi = {10.1109/TKDE.2026.3694421}
}

@inproceedings{tian2022mgnm,
  title = {{When Multi-Level Meets Multi-Interest: A Multi-Grained Neural Model for Sequential Recommendation}},
  author = {Tian, Yu and Chang, Jianxin and Niu, Yanan and Song, Yang and Li, Chenliang},
  booktitle = {Proceedings of SIGIR 2022},
  year = {2022},
  pages = {1632--1641},
  doi = {10.1145/3477495.3532081}
}

@article{zhang2026bipcl,
  title = {{BIPCL: Bilateral Intent-Enhanced Sequential Recommendation via Embedding Perturbation Contrastive Learning}},
  author = {Zhang, Shanfan and Lin, Yongyi and Rao, Yuan},
  journal = {arXiv preprint arXiv:2604.02833},
  year = {2026}
}

@inproceedings{liu2025fame,
  title = {{Facet-Aware Multi-Head Mixture-of-Experts Model for Sequential Recommendation}},
  author = {Liu, Mingrui and Zhang, Sixiao and Long, Cheng},
  booktitle = {Proceedings of WSDM 2025},
  year = {2025},
  doi = {10.1145/3701551.3703552}
}

@inproceedings{wu2020dejavu,
  title = {{D{\'e}j{\`a} vu: A Contextualized Temporal Attention Mechanism for Sequential Recommendation}},
  author = {Wu, Jibang and Cai, Renqin and Wang, Hongning},
  booktitle = {Proceedings of WWW 2020},
  year = {2020},
  doi = {10.1145/3366423.3380285}
}

@inproceedings{mezentsev2024sce,
  title = {{Scalable Cross-Entropy Loss for Sequential Recommendations with Large Item Catalogs}},
  author = {Mezentsev, Gleb and Gusak, Danil and Oseledets, Ivan and Frolov, Evgeny},
  booktitle = {Proceedings of RecSys 2024},
  year = {2024},
  pages = {475--485},
  doi = {10.1145/3640457.3688140}
}

\end{document}